\documentclass[prb, twocolumn,superscriptaddress,nofootinbib]{revtex4-2}
\makeatletter
\def\widetext@rule{}
\makeatother
\usepackage{epsfig}
\usepackage{amsmath}
\usepackage{graphicx}
\usepackage{color}
\usepackage[normalem]{ulem}
\usepackage[usenames,dvipsnames]{xcolor}
\usepackage[colorlinks=true,citecolor=Cerulean,linkcolor=RubineRed,urlcolor=Cerulean]{hyperref}
\usepackage{amsfonts,amssymb}
\usepackage[english]{babel}
\usepackage{hyperref}
\usepackage{lipsum}
\usepackage{graphics}
\usepackage{array}
\usepackage{tabu}
\usepackage{bm}
\usepackage{float}
\usepackage{setspace}
\usepackage{xcolor}

\newcommand{\be}{\begin{equation}}
\newcommand{\ee}{\end{equation}}
\newcommand{\ba}{\begin{eqnarray}}
\newcommand{\ea}{\end{eqnarray}}

\newcommand{\non}{\nonumber}
\newcommand{\bra}[1]{\langle #1|}
\newcommand{\ket}[1]{|#1\rangle}

\usepackage{lipsum}

\begin{document}
\title{ Shortcuts to adiabaticity assisted finite-time many-body quantum  Stirling engine }

\author{Shishira Mahunta}
\author{Victor Mukherjee}

\affiliation{Department of Physical sciences, IISER Berhampur,  Berhampur 760003, India}
%%------Abstract-------
\begin{abstract}
In this work  we study the performance of a finite-time   many-body quantum Stirling engine in the presence of shortcuts to adiabaticity (STA). In general, inherent non-adiabatic excitations in finite-time quantum engines reduce their output, while STA using unitary control has been shown to be highly beneficial for enhancing the performance of such engines. However, whether STA in the presence of dissipation can  have similar beneficial effects on the operation of finite-time quantum engines is an open question, which we address in this work.
 We construct a STA protocol combining counterdiabatic driving and a recently developed engineered dissipation technique, to realize fast isothermal and thermalization strokes, while preserving the instantaneous Gibbs-state trajectory for all times. Using the example of a transverse-field Ising model working medium  close to criticality, we show that STA provides a significant advantage in the fast-driving regime, as compared to other protocols in the absence of control. We further find that the cost of STA can reduce the efficiency, however, the advantages incurred for short cycle times persist even in the presence of such additional costs of control. 
\end{abstract}
\medskip
\maketitle

\section{Introduction}

Quantum thermal machines, including quantum heat engines and refrigerators, provide a platform for understanding
energy conversion and thermodynamic processes at the
microscopic scale~\cite{alicki1979quantum, kosloff1984quantum, gelbwaser13minimal,
goold2016role,vinjanampathy2016quantum, cangemi24quantum}. The associated quantum properties-- such as quantum coherence, entanglement and quantum fluctuations, can significantly influence the thermodynamic performance of these machines~\cite{kosloff2014quantum,pekola2015towards,binder2018thermodynamics}. Consequently, in recent years a plethora of theoretical \cite{park13heat, hardal2015superradiant, uzdin2015equivalence,  gauthameshwar25quantum} and experimental \cite{peterson19experimental, kim22a, koch23a} works have studied the thermodynamics of quantum engines, and aimed to use the inherent quantum properties of the above setups to enhance their performance. 
Of particular interest are finite-time quantum engines,
where the competition between external driving and
dissipation determines the work extraction, efficiency,
and power output \cite{cakmak19spin, dann20quantum, mckeever25finite}.

A central challenge in operating finite-time quantum heat engines
 is the generation of non adiabatic
excitations during arbitrary fast driving. While quasistatic
operation allows the working medium (WM) to evolve in time in the absence of non-adiabatic excitations, it requires infinitely long
cycle durations, and consequently yields vanishing
power. In contrast, finite-time operation generally
drives the system away from equilibrium, thereby reducing
the output work and efficiency below their quasistatic counterparts \cite{dann20quantum}. In this respect, shortcuts to
adiabaticity (STA) provide a possible route to
overcoming these limitations by reproducing
prescribed adiabatic trajectories in finite
times~\cite{berry2009transitionless,
torrontegui2013shortcuts,gueryodelin2019shortcuts}.
Such control protocols have been investigated
for improving the performance of quantum thermal
machines~\cite{delcampo2014more,deng2013boosting,
abah2017energy,hartmann2020many,funo2019speeding,abah2019shortcut}  and has been realized experimentally using superconducting circuits \cite{vepsalainen2019superadiabatic,vepsalainen2020simulating}. Implementing STA in quantum many-body systems can be
particularly challenging near criticality, where the
closing of the energy gap can enhance nonadiabatic
excitations \cite{del2012assisted}. Furthermore, the exact counterdiabatic
(CD) Hamiltonian can involve long-range and multibody
interaction terms \cite{del2012assisted,mahunta2026long}, motivating the development of
approximate CD protocols involving experimentally
accessible interactions \cite{sels2017minimizing}.

Importantly, in general till now the application of STA in quantum heat engines has been  restricted to  control of the associated unitary dynamics only. On the other hand, improving the performance of generic finite-time quantum thermal machines may demand extending the STA protocol to open quantum systems as well, through control of
 both unitary as well as  dissipative dynamics.
Relatedly, recent developments have demonstrated that suitably
engineered counterdiabatic Hamiltonians and
dissipative processes can indeed enforce an instantaneous
thermal-state trajectory even under finite-time
driving~\cite{alipour2020shortcuts,
mahunta2025shortcuts, mahunta2026long}. This presents us with the possibility of implementing STA in  quantum heat engines, in the form of finite-time isothermal 
and thermalization processes, through control of the associated unitary and non-unitary dynamics. Notably, STA combined with shortcut to thermalization has been shown to be beneficial for improving the output of a quantum Otto cycle comprising a harmonic oscillator WM \cite{pedram23a}.

In this work, we investigate a finite-time quantum
Stirling engine with transverse-field Ising model as its WM. As described in  detail in Sec. \ref{sec:stirling}, a Stirling cycle comprises four non-unitary strokes, thereby making control of unitary as well as non-unitary dynamics essential for implementation of STA in this engine \cite{sur23quantum}. 
We compare an STA-assisted cycle, which follows the
instantaneous Gibbs-state trajectory, with a protocol which allows the WM to follow the
instantaneous Gibbs-state trajectory only in the limit of slow driving, and  two additional
protocols without STA in which the dissipative
dynamics is constructed in the eigenbasis of the
final Hamiltonian of each driven stroke. The latter
protocols are non-thermal in nature \cite{niedenzu2016operation}, and differ in whether additional relaxation
is introduced at the end of the driven strokes. We show that STA
provides a significant advantage at short driving
times, whereas the non-thermal protocols can
achieve higher work output and efficiency in the
slow-driving regime, which can be attributed to the ergotropy  involved in such protocols \cite{rossnagel2014nanoscale, niedenzu2018quantum}. We explain their asymptotic
behavior in terms of the stationary states of the
corresponding Liouvillians and examine how additional
relaxation modifies heat exchange without affecting
the extracted work. Finally, we investigate the
energetic cost of counterdiabatic control applied here \cite{abah2019energetic}.

This paper is organized as follows. In Sec.~\ref{sec:model} we introduce the 
WM, and then describe the quantum
Stirling cycle operations and define the relevant thermodynamic quantities in Sec. \ref{sec:stirling_cycle}. In Sec.~\ref{sec:nonthermal_bath_engine}
we probe the finite-time operation of the engine without STA, considering both thermal and nonthermal
reservoir models phenomenologically. In Sec.~\ref{sec:STA_engine} we
construct the STA protocols for the driven isothermal and thermalization strokes, derive the corresponding
thermodynamic quantities, and compare the performance
of the different operating protocols, including the
energetic cost of STA protocol. Finally, we
summarize our findings in Sec.~\ref{sec:Conclusion}.

\section{Quantum Stirling Cycle}
\label{sec:stirling}
\subsection{Model}
\label{sec:model}

We consider a quantum Stirling engine whose WM undergoes a quantum phase transition. The working substance is the one-dimensional transverse-field Ising model (TFIM) comprising $L$ spin-$1/2$s, described by the time-dependent Hamiltonian
\begin{equation}
\label{Eq:model}
H_0(t)
=
-\frac{1}{2}
\left[
\sum_{j=1}^L \sigma_j^x \sigma_{j+1}^x
+
h(t)\sum_{j=1}^L \sigma_j^z
\right],
\end{equation}
where $\sigma_j^{\alpha}$ denotes a Pauli operator at site $j$ acting along direction $\alpha=x,z$ and $h(t)$ is the transverse magnetic field which acts as the external control parameter of the engine. Throughout this paper we set $\hbar = k_B = 1$. The TFIM exhibits a quantum phase transition at the critical field $|h|=1$, separating a ferromagnetic phase from a paramagnetic one \cite{sachdev99quantum, pfeuty1970one, lieb61two}.

The model (Eq.~\ref{Eq:model}) can be mapped to a system of free fermions through a Jordan–Wigner transformation followed by a Fourier transformation \cite{lieb61two}. As a consequence, the Hamiltonian decomposes into independent momentum sectors  \cite{pfeuty1970one, keck2017dissipation, bandyopadhyay2018exploring}:

\ba
H_0(t)&=&\sum_k H_{0k}(t)\non\\
H_{0k}(t)&=& 
\begin{bmatrix}
h(t)+\cos k & 0 & 0 & i\sin k \\ 
0 & 0 & 0 & 0 \\
0 & 0 & 0 & 0 \\
-i\sin k & 0 & 0 & -[h(t)+\cos k]
\end{bmatrix},
\label{eq:H_0k}
\ea
while the state of system $\rho(t)$ at any time $t$ assumes the direct product form $\rho(t) = \otimes_k \rho_k(t)$. 

The instantaneous eigen energies are
\begin{equation}\label{eq:spectrum}
E_m^{(k)}(t)=s_m\epsilon_k(t),
\qquad
(s_1,s_2,s_3,s_4)=(-1,0,0,1),
\end{equation}
where $\epsilon_k(t)=
\sqrt{[h(t)+\cos k]^2+\sin^2 k}$.

\subsection{Cycle operations and thermodynamics}
\label{sec:stirling_cycle}
\begin{figure}[t]
\centering
\includegraphics[width=\linewidth]{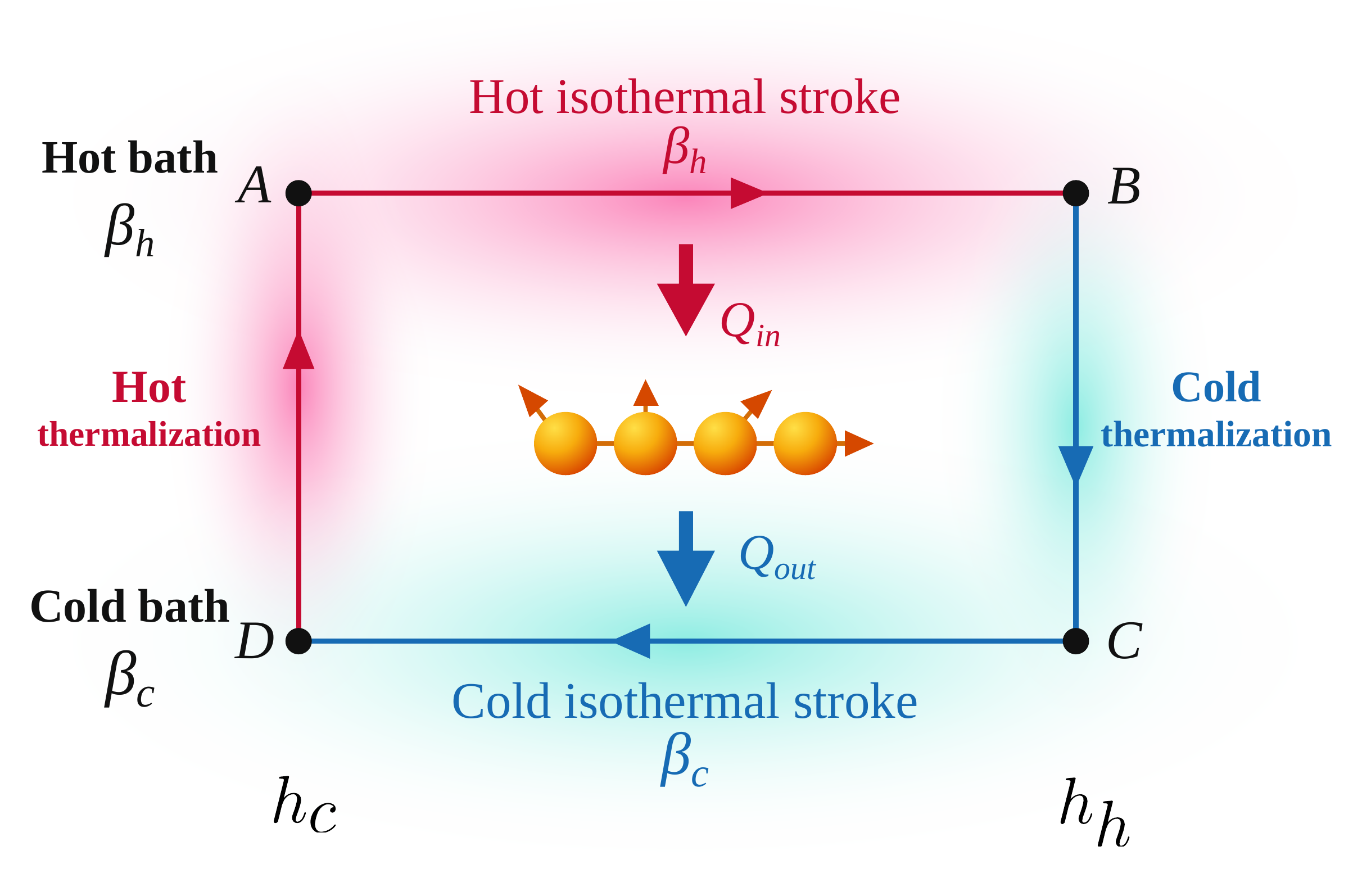}
\caption{Schematic illustration of the quantum Stirling engine in presence of  the two alternating baths at inverse temperatures $\beta_h$ and  $\beta_c$. The x-axis shows the magnetic field of the TFIM working medium which varies in driven isothermal stroke $A\to B$ and $C \to D$.}
\label{fig:Model}
\end{figure}

The Stirling cycle consists of four strokes, as shown schematically in Fig.~\ref{fig:Model}. The WM evolves through the sequence of states $A\rightarrow B\rightarrow C\rightarrow D\rightarrow A$ while being alternately coupled to hot and cold reservoirs characterized by the inverse temperatures $\beta_h$ and $\beta_c$ respectively, as detailed below:

\paragraph*{Stroke 1: Hot isothermal drive $(A\rightarrow B)$.}
The transverse field $h(t)$ is driven from $ h_c$ to $ h_h$ during a finite time interval $\tau_{AB}$ while the WM remains coupled to a Fermionic hot bath at inverse temperature $\beta_h$, such that each $k$-mode evolves independently in the presence of this bath (see below).
\paragraph*{Stroke 2: Cold thermalization  $(B\rightarrow C)$.} 
 The WM is disconnected from the hot bath and coupled to a cold bath at inverse temperature $\beta_c$ for a time duration $\tau_{BC}$. During this stroke the Hamiltonian is kept fixed at $H_0(h_h)$, and for long enough $\tau_{BC}$ each $k$ mode of the system relaxes toward the corresponding Gibbs state at C: 
\ba
\rho^{\rm th}_{k,C}=
\frac{e^{-\beta_c H_{0k}(h_h)}}{Z_c^k(h_h)},
\qquad
Z^k_c(h)=Tr\left[e^{-\beta_c H_{0k}(h)}\right].
\label{rhoth}
\ea

\paragraph*{Stroke 3: Cold isothermal drive $(C\rightarrow D)$.}
The transverse field is driven back from $ h_h$ to $ h_c$ during a time interval $\tau_{CD}$ while the system remains coupled to the Fermionic cold bath at inverse temperature $\beta_c$.

\paragraph*{Stroke 4: Hot thermalization $(D\rightarrow A)$.}
The system is disconnected from the cold bath and reconnected to the hot bath, while the Hamiltonian is kept fixed at $H_0(h_c)$ for a time duration $\tau_{DA}$. For long enough $\tau_{DA}$, each $k$ mode of the system relaxes back to the corresponding initial Gibbs state:
\begin{equation}\label{eq:rho_A_thermal}
    \rho^{th}_{k,A} = e^{-\beta_h H_{0k}(h_c)}/ Z^{k}_h(h_c),
\end{equation} 
thereby completing the cycle. 

Both driven isothermal strokes use a linear ramp as follows: 
\begin{equation}
    h_{AB}(t) = h_c + (h_h- h_c)t/\tau_\alpha, \quad h_{CD}(t) = h_h + (h_c- h_h)t/\tau_\alpha, 
\end{equation}
where $1/\tau_\alpha$ ($ \alpha = AB , CD)$ characterizes the speed of the driving during isothermal strokes $A\to B( C\to D)$. Notably, the energy gap closes at the critical points $h(t)=\pm1$ for momenta $k=0,\pi$,  during the isothermal strokes  \cite{lieb61two,dutta15quantum}. In an ideal isothermal process, the WM remains in thermal equilibrium with the bath throughout  the process. However, here we consider the practical scenario of a finite time engine, such that the WM deviates from the instantaneous Gibbs state during the isothermal drives. 
As we discuss below, the non-adiabatic excitations incurred during the isothermal strokes can reduce the work output and efficiency in finite-time Stirling engines. Consequently, as we discuss in the next sections, this motivates the application of STA protocol aimed at improving the performance of finite-time Stirling engines \cite{mahunta2025shortcuts}.

\label{subsec:thermodynamic_performance}

Here we consider the sign convention that energy is  positive (negative) if it flows into (out of) the WM.  Let $Q_{\rm in}$ and $Q_{\rm out}$ denote the net exchange between the WM and the hot reservoir or the cold reservoir, respectively. Therefore for the four-stroke cycle considered here we have
\ba
Q_{\rm in} &=& \sum_k Q_{\rm in}^{(k)};~~~~~Q_{\rm out} = \sum_k Q_{\rm out}^{(k)}\non\\
Q_{\rm in}^{(k)} &=& Q_{AB}^{(k)}+Q_{DA}^{(k)},\non\\
\quad Q_{\rm out}^{(k)} &=& Q_{BC}^{(k)}+Q_{CD}^{(k)}.
\label{eqheat}
\ea
Here $Q_{ij}$ denotes the heat flow during the i$\to$j stroke, and we have the used the direct product nature of the WM \cite{alicki1979quantum,kosloff1984quantum, lenard1978thermodynamical}, such that
\ba  
\dot{Q}_{ij}^{(k)} = {\rm Tr}[H_{0k}(t)\dot\rho_k(t)]_{ij}.
\label{eqQij}
\ea
The net work output per cycle is $W_{\rm tot}=Q_{\rm in}+Q_{\rm out} = \sum_k W_{\rm tot}^{(k)}$. We note that work is non-zero only during the driven isothermal stroke  $A \to B$ and $C \to D$. In contrast during the thermalization strokes $B \to C $ and $D \to A $, the Hamiltonian remains fixed and the energy exchange accounts only for the heat flow between the WM and  the corresponding reservoir. 
Engine operation requires $W_{\rm out} < 0 , Q_{\rm in } > 0 $ and $Q_{\rm out } < 0$. The efficiency and power output are then \begin{equation}
\eta=\frac{-W_{\rm out}}{Q_{\rm in}},
\qquad
\mathcal{P}=\frac{W_{\rm out}}{\tau},
\label{eqetaP}
\end{equation}

Here $\tau= \tau_{AB} + \tau_{BC}
+ \tau_{CD} + \tau_{DA}$ denotes the total duration
of each cycle. For simplicity, we consider equal
durations for the two driven isothermal strokes,
$\tau_{AB} = \tau_{CD}$, and assume ideal
thermalization during the strokes $B\to C$ and
$D\to A$. In evaluating the power output, we neglect
the duration of the thermalization strokes and consider
only the total driving duration, such that
$\tau \approx 2\tau_{AB}$.
\section{Stirling engine without STA}
\label{sec:nonthermal_bath_engine}

We first consider the finite-time operation of the Stirling 
engine in the absence of STA controls. Throughout this section, 
we assume that the WM reaches thermal equilibrium with the 
respective reservoirs at the end of the thermalization strokes 
$B\to C$ and $D\to A$ (see Eqs.~\eqref{rhoth} and 
\eqref{eq:rho_A_thermal}). During the driven isothermal strokes 
$A\to B$ and $C\to D$, however, the WM generally evolves out of 
thermal equilibrium, when it is driven at a finite rate.

\subsection{Dissipative dynamics and energy exchange}

The dynamics of the $k$-th mode 
of the WM in the presence of a reservoir is described by the 
Markovian master equation
\begin{equation}
\label{eq:master_equation_without_STA}
\dot{\rho}_k(t)
=
-i\left[H_{0k}(t),\rho_k(t)\right]
+
\mathcal{D}_{k,\nu}(t)[\rho_k(t)],
\end{equation}
where $\nu=h,c$ denotes the hot and cold reservoirs, 
respectively. The dissipator is given by
\begin{align}
\mathcal{D}_{k,\nu}(t)[\rho_k]
={}&
\sum_{m\neq n}\Gamma_{mn,k}^{(\nu)}(t)
\Bigg[
L_{mn,k}^{(\nu)}(t)\rho_k
L_{mn,k}^{(\nu)\dagger}(t)
\nonumber\\
&-
\frac{1}{2}
\left\{
L_{mn,k}^{(\nu)\dagger}(t)
L_{mn,k}^{(\nu)}(t),\rho_k
\right\}
\Bigg],
\label{eq:general_dissipator}
\end{align}
where $L_{mn,k}^{(\nu)}(t)$ denotes the jump operator 
for the $k$-th mode, and $\Gamma_{mn,k}^{(\nu)}(t)$ is the 
corresponding transition rate. Depending on the choice of 
the jump operators and the associated transition rates, 
we consider the following two reservoir models for the driven isothermal strokes. 

\textbf{(i) Instantaneous Thermal (InT) reservoir.}
We first consider a thermal reservoir characterized by the 
inverse temperature $\beta_\nu$, for which the jump operators 
are constructed in the instantaneous energy eigenbasis $\ket{m^k(t)}, \ket{n^k(t)}$ of 
$H_{0k}(t)$, such that
$L_{mn,k}^{(\nu)}(t)=\ket{m^k(t)}\bra{n^k(t)}$ and
\begin{equation}
\frac{\Gamma_{mn,k}^{(\nu)}}
{\Gamma_{nm,k}^{(\nu)}}
=
\exp\left[
-\beta_\nu
\left(E^{k}_{m}(t)-E^{k}_{n}(t)\right)
\right].
\label{eq:kms_instantaneous}
\end{equation}
Here $E^{k}_{m}(t), E^{k}_{n}(t)$ denote the instantaneous energy eigenvalues of $H_{0k}(t)$ with $E^{k}_{m}(t) \geq E^{k}_{n}(t)$ $\forall~t$, and $\Gamma_{mn,k}^{(\nu)} = \gamma_0$ characterizes the overall relaxation rate. 
For this choice of dissipators, the instantaneous Gibbs state 
 \begin{equation}
 \rho_k^{(\rm th)}(t)
 =
 \frac{e^{-\beta_\nu H_{0k}(t)}}
 {\operatorname{Tr}
 \left[e^{-\beta_\nu H_{0k}(t)}\right]}
 \label{eq:CT_Gibbs_state}
 \end{equation}
is a stationary state of the  instantaneous Liouvillian.
Consequently, in the limit of sufficiently slow driving 
relative to the relaxation timescale, $\tau \gg \gamma_0^{-1}$, the WM follows the 
instantaneous Gibbs trajectory, thereby recovering the quasistatic Stirling cycle. For finite driving times, however, the WM generally deviates from this trajectory.

\textbf{(ii) Nonthermal (NT) reservoir.}
The dissipator considered above is explicitly time dependent, through the dependence of both the jump operators and the transition rates  on the instantaneous Hamiltonian of the WM. Engineering such a dissipator in general requires continuous adjustment of the system-reservoir coupling in accordance with the driving protocol. This motivates us to explore the possibility of operating the engine with a time-independent dissipator. To this end, we consider an alternative, phenomenologically constructed reservoir, for which the jump operators are defined in the energy eigenbasis of the final Hamiltonian of the respective driven stroke. Specifically, we choose
\begin{equation}
L_{mn,k}^{(\nu)}
=
\ket{m^k_{\rm fin}}\bra{n^k_{\rm fin}},
\label{eq:fixed_jump_operators}
\end{equation}
where $
H_{0k}(h_{\rm fin})\ket{m^k_{\rm fin}}
=
E_{m,k}^{\rm fin}\ket{m^k_{\rm fin}}
$, and $h_{\rm fin} = h_h$ ($h_{\rm fin} = h_c$) for the stroke $AB$ ($CD$).
The corresponding transition rates are chosen to satisfy 
detailed balance with respect to the final Hamiltonian:
\begin{equation}
\frac{\Gamma_{mn,k}^{\rm fin}}
{\Gamma_{nm,k}^{\rm fin}}
=
\exp\left[
-\beta_\nu
\left(E_{m,k}^{\rm fin}-E_{n,k}^{\rm fin}\right)
\right].
\label{eq:kms_fixed_basis}
\end{equation}
The choice of the final Hamiltonian as the reference for 
constructing the dissipator ensures that
unlike the case of the instantaneous thermal  reservoir introduced above, the instantaneous 
stationary state  $\rho_{k,\rm ss}^{(\nu)}$ of the Liouvillian generally differs from 
 the instantaneous Gibbs state $\rho_k^{(\rm th)}(t)$ of the WM. This in turn results in the reservoir being non-thermal, such that the WM remains out of thermal equilibrium even in the limit of 
arbitrarily slow driving.

\begin{figure}
    \centering
    \includegraphics[width=\linewidth]{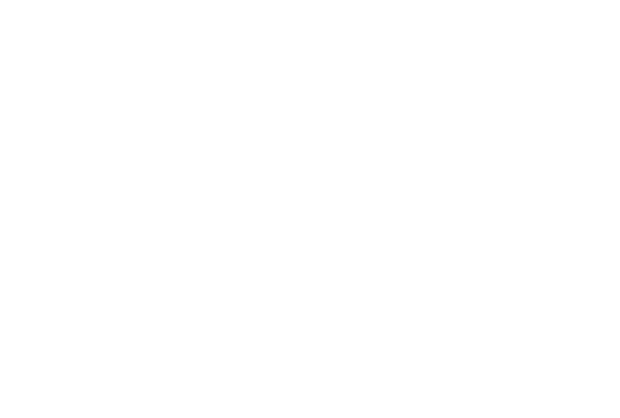}
    \caption{Schematic illustration of the quantum  Stirling engine with NT-2 protocol. B$^{\prime}$ $\to$ B and D$^{\prime}$ $\to$ D denote the waiting times at the end of the isothermal strokes.}
    \label{fig:Schematic_Strlng_NT}
\end{figure}

Below we consider NT reservoirs with two distinct operating protocols: i) one in which the WM remains out of thermal equilibrium at B and D, owing to the finite-time nature of the driven strokes A$\to$B and C$\to$D (termed as NT-1), and ii) the other in which we consider a waiting time at the end of the driven strokes A$\to$B and C$\to$D with the corresponding field kept constant at the final value   (termed as NT-2). In the latter case, the isothermal stroke A $\to$ B (C $\to$ D) is divided into two parts - A $\to$ B$^{\prime}$ (C $\to$ D$^{\prime}$) during which the field is driven from $h_h$ to $h_c$ ($h_c$ to $h_f$), while the Hamiltonian is kept constant during the waiting time B$^{\prime}$ $\to$ B (D$^{\prime}$ $\to$ D), thereby completing the cycle (see Fig. \ref{fig:Schematic_Strlng_NT}). We assume the waiting times are sufficiently long    such that the WM comes to thermal equilibrium with the baths at inverse temperatures $\beta_h$ and $\beta_c$, respectively, at B and D (see Fig. (\ref{fig:Schematic_Strlng_NT})). 

We note that since the additional relaxation strokes  in NT-2
occur at fixed Hamiltonian, they do not contribute
to the work output, thereby giving
\begin{equation}
W^{\rm out}_{\rm NT1}(\tau)
=
W^{\rm out}_{\rm NT2}(\tau).
\label{eq:NT_equal_work}
\end{equation}
as seen in the Fig. \ref{fig:power_effciecy}a.  On the other hand, these relaxation strokes modify the heat exchanged with the reservoirs, such that
$Q_{B'B}=U_B-U_{B'}$ and
$Q_{D'D}=U_D-U_{D'}$, where
$U_X={\rm Tr}(\rho_XH_X)$ is the internal energy of the state, $\rho_X$. Consequently we obtain 
\begin{equation}
Q^{\rm in}_{\rm NT2}
-
Q^{\rm in}_{\rm NT1}
=
Q_{B'B}-Q_{D'D},
\label{eq:NT_heat_difference}
\end{equation}
which in turn results in different efficiencies for NT-1 and NT-2 (see Fig. \ref{fig:power_effciecy}b). \par 
%\textbf{(ii) Slow driving.}

\subsubsection{Output  in the quasistatic limit}
In the slow-driving regime, $\tau\gg 1/\gamma_0$,
the WM approximately follows the instantaneous stationary
state $\rho_{k,\rm ss}^{(\nu)}(h)$ of the Liouvillian
in Eq.~\eqref{eq:general_dissipator}. Consequently for sufficiently slow
driving, the evolution becomes independent of the
driving speed, and the extracted work approaches
a $\tau$-independent saturation value
\begin{equation}
W_{\rm out}^{\infty}
=
\sum_k\int_{h_c}^{h_h}
\left[
M_{k,\rm ss}^{(c)}(h)
-
M_{k,\rm ss}^{(h)}(h)
\right]dh,
\label{eq:NT_asymptotic_work}
\end{equation}
where
\begin{equation}
M_{k,\rm ss}^{(\nu)}(h)
=
{\rm Tr}\left[
\rho_{k,\rm ss}^{(\nu)}(h)
\frac{\partial H_{0k}}{\partial h}
\right].
\label{eq:NT_asymptotic_work2}
\end{equation}
Furthermore, in this regime
$\rho_{B'}\to\rho_B^{\rm th}$ and
$\rho_{D'}\to\rho_D^{\rm th}$,
so that the additional relaxation in NT-2
becomes unnecessary, and we get 
$Q_{B'B},Q_{D'D}\to0$,
thus implying identical
outputs for NT-1 and NT-2.

\begin{figure*}[t]
    \centering
    \includegraphics[width=01\linewidth]{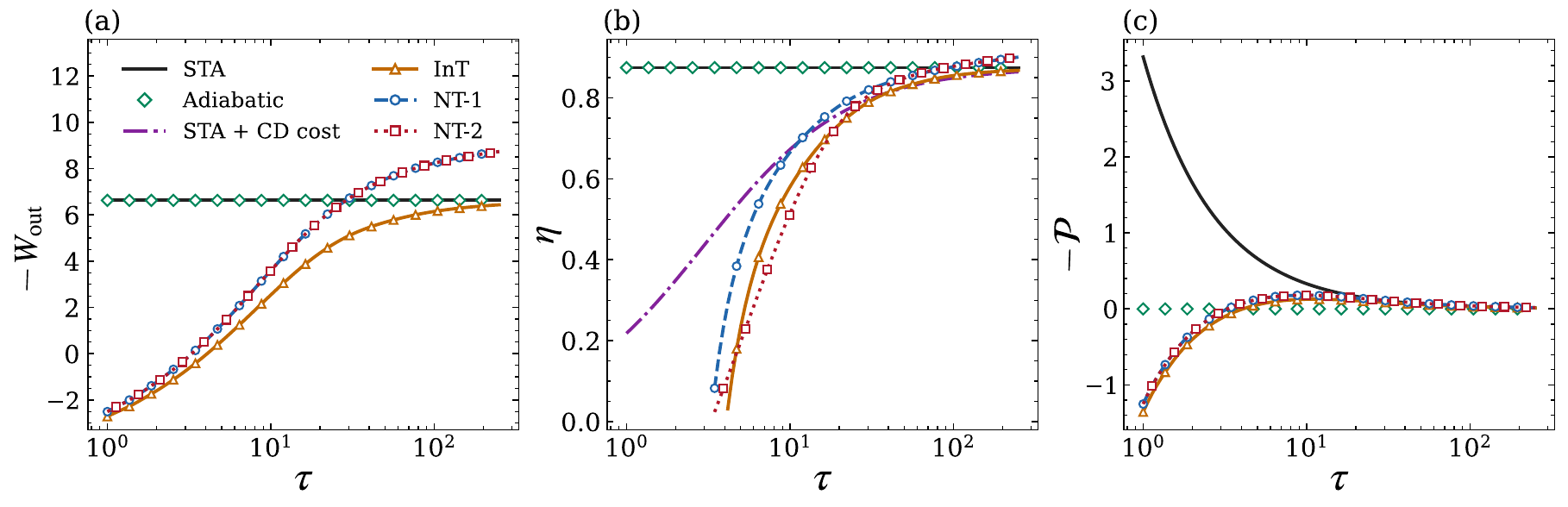}
    \caption{Comparison of the (a) work output, (b) efficiency and (c) power of the Stirling engine for  different  protocols as functions of the cycle duration $\tau$. As shown here, STA engine outperforms all other protocols in the small $\tau$ regime. 
    The following parameters are used, $ h_c =-10$, $h_h=0$, $\beta_h = 0.1 $, $\beta_c = 10$ $\gamma_0 = 0.1$.}
    \label{fig:power_effciecy}
\end{figure*}

Furthermore, as shown in Fig.~\ref{fig:power_effciecy}(a),(b), in all the above three protocols InT, NT-1 and NT-2, the work output and the efficiency saturate to $\tau$-independent constant values determined by Eqs. \eqref{eq:NT_asymptotic_work} and \eqref{eq:NT_asymptotic_work2} in this limit, while as expected, the power vanishes  in the same regime(see Fig.~\ref{fig:power_effciecy}(c)). Notably, the NT-1 and NT-2 engines can even outperform all the other protocols introduced here, which can be attributed to the ergotropy gained due to the non-thermal natures of the associated baths \cite{abah2014efficiency, niedenzu2018quantum}.  

In contrast to the above quasistatic results, $\eta$ and $W_{\rm out}$ vanish in the limit of small $\tau$ for InT, NT-1 and NT-2, with these protocols ceasing to operate as engines for $\tau \to 0$ (signified by positive $W_{\rm out}$ in Fig. \ref{fig:power_effciecy}a), owing  to the non-adiabatic excitations generated in this regime (see App.~\ref{App:work_limiting_regimes} for details). As mentioned earlier, this reduction of output for small $\tau$ necessitates the use of control protocols to ensure that the WM
follows the instantaneous
thermal state in finite times. In the following
section, we investigate how such controlled
thermal-state tracking modifies the work
extraction, heat exchange, and overall
thermodynamic performance of the engine, through the application of STA. 

\section{ Stirling engine with shortcuts to adiabaticity}
\label{sec:STA_engine}

The technique of STA, which was originally developed for nullifying non-adiabatic excitations in closed out-of-equilibirum quantum systems \cite{berry2009transitionless,torrontegui2013shortcuts,gueryodelin2019shortcuts}, has proven to be invaluable in designing high-performing quantum thermal machines \cite{delcampo2014more, abah2018performance, hartmann2020many}. The extension of the same in open quantum systems have been developed in the recent years \cite{alipour2020shortcuts, mahunta2025shortcuts, mahunta2026long}. However, whether such non-unitary STA is beneficial for enhancing the performance of a finite-time many-body quantum engine is an open question, which we address in the following section.
.

\subsection{STA for driven open quantum systems}
\label{subsec:STA_open}
We now apply STA aimed at ensuring instantaneous thermal trajectory Eq. \eqref{eq:CT_Gibbs_state} during the isothermal strokes $A \to B$ and $C \to D$, and fast thermalization during the strokes $D \to A$ and $B \to C$.
Following Refs.~\cite{alipour2020shortcuts, mahunta2025shortcuts, mahunta2026long}, the desired trajectory is enforced through the engineered Lindblad master equation  
\ba
\dot{\rho}(t)
=
-i\left[H_{\rm STA}(t),\rho(t)\right] &+& \sum_{m,n}\Gamma^{\rm CD}_{mn}(t)(L^{\rm CD}_{mn}\rho(t)L_{mn}^{\rm CD \dagger} \non\\
&-&\frac{1}{2}\{L_{mn}^{\rm CD \dagger}L^{\rm CD}_{mn},\rho(t)\}). 
\label{eq:generic_lindblad}
\ea
Here the coherent dynamics is generated by
\begin{equation}
H_{\rm STA}(t)=H(t)+H_{CD}(t),
\end{equation}
while
\begin{equation}
H_{CD}(t)=
i\hbar \sum_n
\left(
|\partial_t n\rangle\langle n|
-
\langle n|\partial_t n\rangle\,|n\rangle\langle n|
\right)
\label{eq:Hcd_generic}
\end{equation}
is the counterdiabatic Hamiltonian associated with $H(t)$ \cite{berry2009transitionless,del2012assisted}. The jump operators and transition rates are chosen as
\begin{equation}
L^{\rm CD}_{mn} =|m\rangle\langle n|,
\qquad
\Gamma^{\rm CD}_{mn}(t)=\frac{\dot p_m(t)}{r\,p_n(t)},
\label{eq:generic_jump_rates}
\end{equation}
with $r$ being the rank of $\rho(t)$, and $p_m(t)$ is the instantaneous Gibbs population of the $m$-th energy level. Notably, the eigenstates $\ket{m}$ become time-independent during the thermalization strokes, when the bare Hamilotinian is kept fixed, while they rotate along with the time-dependent Hamiltonian during the isothermal strokes. 

For the Stirling engine studied here, the above framework is used to engineer two different finite-time strokes:  
(i) a \emph{fast driven isothermal process}, in which the Hamiltonian is driven at fixed bath temperature  while the state remains in thermal equilibrium at all times, and  
(ii) a \emph{fast thermalization process}, in which the Hamiltonian is held fixed while the bath temperature $\beta(t) $ is varied in time so that the state $\rho(t)$ evolves between two thermal states with different temperatures.

\subsection{STA-assisted isothermal and thermalization strokes}
\label{STA_iso_thermal}
We apply the STA protocol to the TFIM Hamiltonian $H_0(t)$ in
Eq.~\eqref{Eq:model} to implement the finite-time isothermal and fast
thermalization strokes of the Stirling cycle, such that the
$k$-th momentum sector follows the instantaneous Gibbs trajectory Eq. \eqref{eq:CT_Gibbs_state} at all times.
The unitary part of
the STA protocol is generated by
$H^{(k)}_{\mathrm{STA}}(t)=H_{0k}(t)+H^{(k)}_{\mathrm{CD}}(t)$,
where \cite{del2012assisted, berry2009transitionless}
\begin{equation}
\label{eq:TFIM_HCD}
H^{(k)}_{\mathrm{CD}}(t)
=
-\frac{\dot h(t)\sin k}{2\epsilon_k^2(t)}\,\sigma_k^y.
\end{equation}
This term suppresses transitions between the
instantaneous eigenstates of $H_{0k}(t)$. During a fast thermalization stroke, the
field is held fixed at $h_h$ or $h_c$ while $\beta(t)$ is varied.
The energy eigenbasis then remains fixed and $H^{(k)}_{\mathrm{CD}}(t)=0$.

On both types of stroke, the dissipative part of the STA protocol
generates the population changes required by
Eq.~\eqref{eq:CT_Gibbs_state}. Following
Eq.~\eqref{eq:generic_jump_rates}, we use the jump operators
$L_{mn}^{\mathrm{CD}(k)}(t)=\ket{m_k(t)}\bra{n_k(t)}$  (see App.(\ref{app:lindblad_operators}) for more details)
with the engineered coefficients
\ba
\label{eq:unified_STA_coefficients}
\Gamma_{mn}^{\mathrm{CD}(k)}(t)
&=&
-\frac{e^{-\beta(E_m^{(k)}-E_n^{(k)})}}{4}
[
\frac{d}{dt}\bigl(\beta E_m^{(k)}\bigr) \non\\
&+&
\tanh\!\left(\frac{\beta\epsilon_k}{2}\right)
\frac{d}{dt}\bigl(\beta\epsilon_k\bigr)
]
\ea
where we have set $r=4$ and the time arguments have been suppressed for brevity. During an isothermal stroke, $\beta$ is fixed and the time derivatives
arise from the changing energy levels. During a fast thermalization
stroke, the field is fixed and only $\beta(t)$ varies
(see Appendix~\ref{App:Thermlaisation_STA}). 

\subsubsection{Heat and Work under STA protocol}
Under the STA protocol, the heat and work for the mode $k$ becomes (see Eqs. \eqref{eqheat} and \eqref{eqQij})
\begin{align}
\dot W_{\rm STA}^{(k)}
&={\rm Tr}\!\left(\rho_k^{(th)}\dot H^{(k)}_{{\rm STA}}\right)
=\dot W_{0}^{(k)}+\dot W_{{\rm CD}}^{(k)},
\nonumber\\
\dot Q_{\rm STA}^{(k)}
&={\rm Tr}\!\left(H^{(k)}_{{\rm STA}}\dot\rho^{(th)}_k\right)
=\dot Q_{0}^{(k)}+\dot Q_{{\rm CD}}^{(k)},
\label{eq:STA_work_heat_decomposition}
\end{align}
where $\dot W^{(k)}_{\alpha}=-{\rm Tr}(\rho^{(th)}_k\dot H^{(k)}_{\alpha})$
and $\dot Q_{\alpha}^{(k)}={\rm Tr}(H^{(k)}_{\alpha}\dot\rho^{(th)}_k)$, for $\alpha = 0, {\rm CD}$. 

As discussed in Refs. \cite{hartmann2020multi} and \cite{mahunta2025shortcuts}, for an exact CD Hamiltonian with
vanishing diagonal matrix elements in the instantaneous
energy basis $\langle n|H_{\rm CD}|n\rangle=0$, the quantities $\dot W_{\rm CD}^{(k)}$ and $\dot Q^{(k)}_{\rm CD}$ vanish along the instantaneous thermal state trajectory $\rho^{(th)}_k$.  
Thus, the work and heat reduce to their bare-Hamiltonian
contributions, 
%\begin{equation}
$\dot W^{(k)}_{\rm STA} =\sum_n p^{(k)}_{n}\dot E^{(k)}_{n}$ and $\dot Q^{(k)}_{\rm STA} =\sum_n E^{(k)}_{n}\dot p^{(k)}_{n}$.
For the spectrum given in Eq. \eqref{eq:spectrum} we obtain, 
\begin{align}
\dot W^{(k)}_{\rm STA}
&=-\dot\epsilon_k\tanh\!\left(\frac{\beta \epsilon_k}{2}\right),\non \\
\dot Q_{\rm STA}^{(k)}
&=-\frac{\epsilon_k}{2}\frac{d(\beta\epsilon_k)}{dt}
 \operatorname{sech}^{2}\!\left(\frac{\beta \epsilon_k}{2}\right).
\label{eq:unified_STA_heat_work}
\end{align}
Eventually, by integrating over the stroke durations and summing over all the momentum modes one can evaluate the total work and heat for the isothermal strokes: (see App. \ref{App:STA_heat_work} for detail)
\ba
W^{AB}_{\rm STA}(h_c\to h_h)
&=
\frac{2}{\beta_h}\sum_k
\ln
\frac{\cosh[\beta_h \epsilon_k(h_h)/2]}
     {\cosh[\beta_h \epsilon_k(h_c)/2]}, \non \\
W^{CD}_{\rm STA}(h_h\to h_c)
&=
\frac{2}{\beta_c}\sum_k
\ln
\frac{\cosh[\beta_c \epsilon_k(h_c)/2]}
     {\cosh[\beta_c \epsilon_k(h_h)/2]}.
     \label{eq:TFIM_STA_work_stroke}
\ea
The corresponding heat exchanges are given by
\begin{align}
Q^{AB}_{\rm STA}
&=\frac{1}{\beta_h}\sum_k
\left\{
\Phi[\beta_h\epsilon_k(h_h)]
-\Phi[\beta_h\epsilon_k(h_c)]
\right\}~~{\rm and}
\nonumber\\
Q_{\rm STA}^{CD}
&=\frac{1}{\beta_c}\sum_k
\left\{
\Phi[\beta_c\epsilon_k(h_c)]
-\Phi[\beta_c\epsilon_k(h_h)]
\right\},
\label{eq:TFIM_STA_isothermal_heat}
\end{align}
where $\Phi(x)=2\ln\cosh(x/2)-x\tanh(x/2)$. As seen from Eq. \eqref{eq:unified_STA_heat_work},  $\dot W^{(k)}_{\rm STA}=0$ during the thermalization strokes B $\to$ C and D $\to$ A, while the corresponding heat flows are given by

\begin{align}
Q_{\rm STA}^{BC}
&=-\sum_k\epsilon_{k}(h_h)
\left[
\tanh\!\left(\frac{\beta_c\epsilon_{k}(h_h)}{2}\right) \right. \non\\
&- \left. \tanh\!\left(\frac{\beta_h\epsilon_{k}(h_h)}{2}\right)
\right],
\nonumber\\
Q^{DA}_{\rm STA}
&=\sum_k\epsilon_{k}(h_c)
\left[
\tanh\!\left(\frac{\beta_c\epsilon_{k}(h_c)}{2}\right) \right.\non\\
&- \left.\tanh\!\left(\frac{\beta_h\epsilon_{k}(h_c)}{2}\right)
\right].
\label{eq:TFIM_STA_thermalization_heat}
\end{align}

 Combining Eqs. \eqref{eq:TFIM_STA_work_stroke} - \eqref{eq:TFIM_STA_thermalization_heat} one gets
\begin{equation*}
    \eta_{\rm STA} = -\mathcal{W}_{\rm STA}^{\rm tot}/ Q_{\rm STA}^{\rm in} \quad  \text{and}  \,\,\,~~~ \mathcal{P}_{STA} = W_{\rm STA}^{\rm tot}/ \tau,
\end{equation*}
where $W^{\rm tot}_{\rm STA} = W^{AB}_{\rm STA} + W^{CD}_{\rm STA}$ and $Q_{\rm STA}^{\rm in} = Q^{AB} _{\rm STA}+ Q^{DA}_{\rm STA}$ are total work output per cycle and total input heat from the hot bath per cycle, respectively.

\subsubsection{CD cost and modified Efficiency}

In this section we give an estimate of the Frobenius norm based cost of generating the counterdiabatic Hamiltonian
$H_{\rm CD}$ during the isothermal strokes, following  Refs.~\cite{zheng2016cost,abah2019energetic}.
For momentum sector $k$, the cost per unit time is given by (see Eq. (\ref{eq:TFIM_HCD}))
\begin{equation}
\dot{\mathcal C}^{(k)}_{{\rm CD}}(t)
= \lVert H^{(k)}_{{\rm CD}}(t)\rVert_{\rm F}^{2} = 2\left(\frac{\dot h(t) \sin k}{2 \epsilon_k^2(t)}\right)^2,
\label{eq:cd_cost}
\end{equation}
where $\lVert X\rVert_{\rm F}^{2}
 = {\rm Tr}(X^\dagger X)$. 

This results in the following normalized cost over
one cycle:
\ba
    \mathcal C_{\rm CD}
&=& \frac{1}{2}\sum_k\int_0^{\tau} dt ~\dot{\mathcal C}^{(k)}_{{\rm CD}}(t)\non\\
&=& \sum_k\sum_{\alpha\in\{AB,CD\}}\int_{0}^{\tau_\alpha} dt ~ \left(\frac{\dot h(t) \sin k}{2 \epsilon_k^2(t)}\right)^2.
\label{eq:CD_quadratic_measure}
\ea
 
Introducing
$s_{\alpha}(t)=t/\tau_\alpha ~( \alpha = AB, CD)$, and writing
$h_\alpha(s)=h_c+(h_h-h_c)s_{\alpha}$, one arrives at an simplified form of the cost:
\begin{equation}
\mathcal C_{{\rm CD},\alpha}
=
\frac{\mathcal B_\alpha}{\tau_\alpha},
\qquad
\mathcal B_\alpha
=
\frac14\sum_k\int_0^1ds\,
[h_\alpha'(s)]^2
\frac{\sin^2 k}{E_k^4[h_\alpha(s)]}.
\label{eq:CD_duration_scaling}
\end{equation}
As seen from Eq. \eqref{eq:CD_duration_scaling}, shorter cycle durations, which demand stronger control in order to eliminate excitations, are associated with higher costs; here $h^\prime$ denotes the derivative with respect to  $s$, and $\mathcal C_{\rm CD} = \sum_{\alpha}\mathcal C_{{\rm CD},\alpha}$.

The modified efficiency,
taking into account the additional cost expenditure, is therefore given by \cite{abah2018performance}
\begin{equation}
\eta_{\rm STA}^{\prime}
=
\frac{W_{\rm STA}}
{Q^{in}_{\rm STA}+\mathcal{C}_{\rm CD}}
=
\frac{\eta_{\rm STA}}
{1+\mathcal{C}_{\rm CD}/Q^{in}_{\rm STA}}\leq \eta^{\rm STA}.
\label{eq:STA_efficiency_with_cost}
\end{equation}

 \subsubsection{Results}
We compare the
performances of the different Stirling engine protocols introduced above as functions of the cycle duration  $\tau$ in Fig.~\ref{fig:power_effciecy}.
 As a benchmark we also show the results for the infinite-time adiabatic results, in which case the engine operates without any non-adiabatic excitations. Notably, the engineered Gibbs-state trajectory of the STA-assisted engine 
 ensures that the WM  remains in instantaneous thermal equilibrium
throughout the driven isothermal and thermalization strokes. Consequently the work output (see Fig.~\ref{fig:power_effciecy}a) and the efficiency (see Fig.~\ref{fig:power_effciecy}b)  remain equal to their adibatic values, irrespective of the driving time, albeit with finite power (see Fig.~\ref{fig:power_effciecy}c).
 This is in sharp contrast to the InT, NT-1 and NT-2 protocols, in which cases, as already discussed in Sec. \ref{sec:nonthermal_bath_engine}, the output is reduced significantly for small $\tau$, owing to the non-adiabatic excitations.  Notably, when the energetic cost of implementing the CD Hamilotonian in isothermal strokes is taken into account (see Eq.~(\ref{eq:STA_efficiency_with_cost})), the modified efficiency $\eta_{\rm STA}^\prime$  depends on the driving time, with smaller values of $\tau$ reducing the efficiency markedly below their adiabatic counterpart (Cf Fig.~\ref{fig:power_effciecy}b and Eq. \eqref{eq:CD_duration_scaling}). However, the advantages incurred in the output still persist for smaller values of $\tau$, in even in the regime where the other protocols cease to act as engines, thus highlighting the advantages offered by STA in finite-time Stirling engines. On the other hand, the NT-1 and NT-2 engines outperform all other engines for long $\tau$, which as mentioned earlier, can be attributed to the associated ergotropy arising due to the non-thermal nature of these cycles \cite{rossnagel2014nanoscale, niedenzu2018quantum}.

\section{Conclusion}\label{sec:Conclusion}
We have studied the finite-time performance of a quantum Stirling engine using the TFIM  model as the working medium. By combining counterdiabatic driving with engineered dissipation, we constructed  STA-assisted fast isothermal and thermalization strokes  that preserve the instantaneous Gibbs-state trajectory for all times. We show that STA-assisted Stirling cycle produces the adiabatic-limit work output and efficiency at arbitrary driving times. We compare the STA performance with a InT protocol which follows the instantaneous Gibbs state trajectory in the quasistatic limit, and two protocols NT-1 and NT-2, powered by non-thermal baths, in the absence of STA. Our results show that STA offers significant advantages in work output, efficiency and power in all cases in the fast-driving regime. At longer driving times, however, the NT-1 and NT-2 protocols can outperform STA, owing to the ergotropy obtained from the non-thermal baths.  Incorporating the energetic cost of counterdiabatic control reduces the effective STA efficiency; however, the advantages incurred for small $\tau$ persist even in the presence of such costs (see Fig.~\ref{fig:power_effciecy}). Notably, the STA protocol allows the setup to operate with non-zero work output even in the limit of small $\tau$, in the regime where the other protocols cease to act as engines, thus highlighting the distinct advantage offered by STA in fast-driven many-body quantum engines.  

In the present study, the role of quantum criticality
in the finite-time performance of the engine is limited
to the enhancement of nonadiabatic excitations in the
vicinity of the quantum critical point. Other nontrivial
effects of quantum criticality on the performance of
quantum heat engines, for example, explored in Refs. \cite{campi2015power, revathy20universal, piccitto22the, wang2024critical, purkait2022performance,xu2025quantum}, are beyond the scope of the
present work.

One can envisage possible experimental realization
of the STA protocol considered here through digital
quantum simulation, in which unitary control operations
can be combined with engineered dissipative
processes~\cite{lloyd1996universal}. Relatedly, controlled dynamics of trapped-ion systems in the presence of dissipation, through multiqubit gates and optical pumping, have been realized  \cite{barreiro2011open}.
Recent advances in quantum simulation~\cite{lloyd1996universal, georgescu2014quantum, sweke2016digital, daley22practical} also
 offer promising avenues
for implementing the proposed STA protocol.
The nonthermal dissipators considered here could
possibly be implemented in superconducting circuits~\cite{murch2012cavity}
and trapped-ion systems~\cite{barreiro2011open}.
Furthermore, experimental realizations of squeezed
reservoirs~\cite{murch2013squeezed} demonstrate the
feasibility of engineering nonthermal environments
that could be exploited in quantum thermal machines \cite{klaers2017squeezed}.

\section*{ACKNOWLEDGEMENTS}
VM acknowledges support from Anusandhan National Research Foundation (ANRF) through ARG (Project No.
ANRF/ARG/2025/002531/PS).

\appendix

\section{Work extraction in the fast- and slow-driving regimes}
\label{App:work_limiting_regimes}
To understand the reduction of work output in the fast drive regime $\tau \ll 1/\gamma_0$, we first consider the InT protocol, and relate the work exchange during the driven strokes with the non equilibrium free energy and entropy production. We define the
nonequilibrium free energy of the $k$-th mode as \cite{esposito2011second}
\begin{equation}
\mathcal{F}_k^{(\nu)}(t)
=
U_k
-\frac{1}{\beta_\nu}S_k(t),
\end{equation}
where $U_k =  {\rm Tr}[\rho_k(t)H_{0k}]$ and $S_k(t)=-Tr[\rho_k(t)\ln\rho_k(t)]$. The entropy
production rate satisfies \cite{kondepudi2015modern, spohn1978entropy}
\begin{equation}\label{eq:Sphons_th}
\dot{\Sigma}_k^{(\nu)}(t)
=
\dot{S}_k(t)-\beta_\nu\dot{Q}_k(t)
\geq 0.
\end{equation}
Using the first law,
$\dot{U}_k=\dot{Q}_k+\dot{W}_k$, we obtain 
\begin{equation}\label{eq:A3}
\dot{\mathcal{F}}_k^{(\nu)}
=
\dot{W}_k
-\frac{1}{\beta_\nu}\dot{\Sigma}_k^{(\nu)},
\end{equation}
The corresponding instantaneous equilibrium free energy
is given by $F_{k,\rm th}^{(\nu)}(t) = -\frac{1}{\beta_\nu}\ln Z_{\nu,k}(t)$. 
The deviation of the state of the WM from its
instantaneous Gibbs state can be quantified using
the quantum relative entropy \cite{cover1991elements,qian2001relative},
\begin{equation}
\label{eq:relative_entropy}
D\left(\rho_k(t)\Vert
\rho_{k,\rm th}^{(\nu)}(t)\right)
=
\operatorname{Tr}\left[
\rho_k(t)
\left(\ln\rho_k(t)
-\ln\rho_{k,\rm th}^{(\nu)}(t)\right)
\right]\ge 0.
\end{equation}
Using the instantaneous Gibbs state
\begin{equation}
\rho_{k,\rm th}^{(\nu)}(t)
=
\frac{e^{-\beta_\nu H_{0k}(t)}}
{Z_{\nu,k}(t)},
\end{equation}
we obtain
\begin{equation}
\ln\rho_{k,\rm th}^{(\nu)}(t)
=
-\beta_\nu H_{0k}(t)
-\ln Z_{\nu,k}(t)\,\mathbb{I}.
\end{equation}
Substituting the above expression into
Eq.~\eqref{eq:relative_entropy} gives us
\begin{align}
&D\left(\rho_k(t)\Vert
\rho_{k,\rm th}^{(\nu)}(t)\right)
\nonumber\\
&=
\operatorname{Tr}[\rho_k(t)\ln\rho_k(t)]
+\beta_\nu\operatorname{Tr}
[\rho_k(t)H_{0k}(t)]
+\ln Z_{\nu,k}(t)
\nonumber\\
&=
\beta_\nu
\left[
\mathcal{F}_k^{(\nu)}(t)
-F_{k,\rm th}^{(\nu)}(t)
\right].
\end{align}
Consequently, the nonequilibrium free energy can be
expressed as\cite{esposito2011second}
\begin{equation}
\mathcal{F}_k^{(\nu)}(t)
=
F_{k,\rm th}^{(\nu)}(t)
+\frac{1}{\beta_\nu}
D\left(
\rho_k(t)\Vert\rho_{k,\rm th}^{(\nu)}(t)
\right),
\end{equation}
Since each driven stroke begins in the corresponding
Gibbs state, integrating Eq. (\ref{eq:A3}) over the stroke duration
yields
\begin{equation}
\label{eq:work_int_free_energy}
\begin{split}
W_{k,\rm InT}^{(\nu)}
={}&\Delta F_{k,\rm th}^{(\nu)}
+\frac{1}{\beta_\nu}
\Big[
D\left(
\rho_{k,f}^{(\nu)}
\Vert\rho_{k,f}^{\rm th}
\right)
+\Sigma_k^{(\nu)}
\Big],
\end{split}
\end{equation}
where $\Sigma_k^{(\nu)}$ denotes the integrated
entropy production during the corresponding driven
stroke.
In the adiabatic limit the work output reduces
to the equilibrium free-energy difference \cite{esposito2011second}.
Consequently, summing over all momentum modes and
both driven strokes, we obtain (see also fig. (\ref{fig:power_effciecy}(a)) 
\begin{equation}
\label{eq:work_deficit_int}
\begin{split}
&W_{\rm out}^{\rm InT}(\tau)-W_{\rm out}^{\rm InT}(\infty)
\\
&=\sum_{\nu=h,c}\sum_k
\frac{1}{\beta_\nu}
\left[
D\left(
\rho_{k,f}^{(\nu)}
\Vert\rho_{k,f}^{\rm th}
\right)
+\Sigma_k^{(\nu)}
\right]
\geq 0.
\end{split}
\end{equation}

For the NT protocols, however, the dissipator, by construction (see Eq. (\ref{eq:kms_fixed_basis}) of Sec. (\ref{sec:nonthermal_bath_engine}))  satisfy
detailed balance with respect to the final Hamiltonian
$H_{0k}^{\rm fin}$, rather
than the instantaneous Hamiltonian $H_{0k}(t)$.
Consequently, applying Spohn's
inequality~\cite{spohn1978entropy} (see Eq. \ref{eq:Sphons_th}) with respect to
the stationary state of the NT dissipator,
we obtain
\begin{align}
\dot{\Sigma}_{k,\rm NT}^{(\nu)}
&=
-\operatorname{Tr}\left[
\mathcal{D}_{k,\nu}^{\rm NT}[\rho_k]
\left(
\ln\rho_k-\ln\rho_{k,\rm ss}^{(\nu)}
\right)
\right]
\nonumber\\
&=
\dot S_k
-\beta_\nu\operatorname{Tr}\left[
H_{0k}^{\rm fin}
\mathcal{D}_{k,\nu}^{\rm NT}[\rho_k]
\right]
\geq 0.
\label{eq:spohn_NT}
\end{align}
Since the energy exchange between the WM and the
reservoir is given by
$\dot Q_k=\operatorname{Tr}
[H_{0k}(t)\mathcal{D}_{k,\nu}^{\rm NT}[\rho_k]]$,
Eq.~\eqref{eq:spohn_NT} can be rewritten as
\begin{equation}
\dot{\Sigma}_{k,\rm NT}^{(\nu)}
=
\dot S_k-\beta_\nu\dot Q_k
+\beta_\nu\dot{\mathcal J}_k^{(\nu)}
\geq 0,
\label{eq:entropy_production_NT}
\end{equation}
where
\begin{equation}
\dot{\mathcal J}_k^{(\nu)}
=
\operatorname{Tr}\left[
\left(H_{0k}(t)-H_{0k}^{\rm fin}\right)
\mathcal{D}_{k,\nu}^{\rm NT}[\rho_k]
\right]
\label{eq:nonthermal_current}
\end{equation}
quantifies the mismatch between $H_{0k}(t)$ and the final Hamiltonian $H_{0k}^{\rm fin}$ of the dissipator. 

Using Eq.~\eqref{eq:entropy_production_NT}, the
rate of change of the non equilibrium free energy
can be expressed as
\begin{equation}
\dot{\mathcal F}_k^{(\nu)}
=
\dot W_k
-\frac{1}{\beta_\nu}
\dot{\Sigma}_{k,\rm NT}^{(\nu)}
+\dot{\mathcal J}_k^{(\nu)}.
\end{equation}
Following the same procedure as for the InT protocol,
we obtain
\begin{align}
&W_{\rm out}^{\rm NT}(\tau)- W_{\rm out}^{\rm NT}(\infty)
\nonumber\\
&=
\sum_{\nu=h,c}\sum_k
\frac{1}{\beta_\nu}
\left[
D\left(
\rho_{k,f}^{(\nu)}
\Vert\rho_{k,f}^{\rm th}
\right)
+\Sigma_{k,\rm NT}^{(\nu)}
\right]
\nonumber\\
&\quad-
\sum_{\nu=h,c}\sum_k
\mathcal J_k^{(\nu)},
\label{eq:work_deficit_NT}
\end{align}
where
$\mathcal J_k^{(\nu)}
=\int_0^\tau dt\,\dot{\mathcal J}_k^{(\nu)}$.
For sufficiently small $\tau$ one can expect $\mathcal J_k^{(\nu)}$ to be vanishingly small, thus ensuring non-negativity of the L.H.S. of Eq. \eqref{eq:work_deficit_NT}.
Consequently, the work output of the NT protocols remains lower than their adibatic counterpart for fast driving, which in turn necessitates the application of STA in this regime. 
\section{Lindblad operators}
\label{app:lindblad_operators}
Following Ref.~\cite{mahunta2025shortcuts}, we provide the detailed expression of the Lindblad operators used to engineer the fast isothermal and thermalization process in Sec. \ref{STA_iso_thermal}. 
The instantaneous eigenstates of the
bare Hamiltonian $H_{0k}(t)$ [Eq.~\eqref{eq:H_0k}] in Fourier space can be written as \cite{mahunta2025shortcuts}
\begin{equation}
    \ket{m_t^{(k)}} =
    \mathcal{A}^k_{m}(t)\ket{0_k,0_{-k}},
\end{equation}
 with, 
\begin{equation}
\mathcal{A}^k_{m}(t)=
\begin{cases}
u^{k}_{m}(t)+v^{k}_{m}(t)c_k^\dagger c_{-k}^\dagger,
& m=1,4,\\
c_k^\dagger, & m=2,\\
c_{-k}^\dagger, & m=3.
\end{cases}
\label{eq:fermionic_eigenoperators}
\end{equation}
where $c_k(c^\dagger_k)$ represents the fermionic annihilation(creation) operator and $\ket{0_k,0_{-k}}$ denotes vacuum of the $(k,-k)$ sector,
The corresponding instantaneous eigenenergies are given in Eq.(\ref{eq:spectrum}).
The coefficients $u^k_{m}(t)$ and $v^k_{m}(t)$ are given by
\begin{align}
u^k_{1}(t)&=\sin\frac{\vartheta^k(t)}{2},
&
v^k_{1}(t)&=i\cos\frac{\vartheta^k(t)}{2},
\nonumber\\
u^k_{4}(t)&=\cos\frac{\vartheta^k(t)}{2},
&
v^k_{4}(t)&=-i\sin\frac{\vartheta^k(t)}{2},
\end{align}
with $\vartheta^k(t)$ defined through
\begin{equation}
\cos\vartheta^k(t)=\frac{h(t)+\cos k}{\epsilon_k(t)},
\qquad
\sin\vartheta^k(t)=\frac{\sin k}{\epsilon_k(t)}.
\end{equation}
Now, using $\ket{0_k,0_{-k}} \bra{0_k,0_{-k}}= (1-\hat{n}_k)(1-\hat{n}_{-k})$ where $\hat{n}_{\pm k}=c_{\pm k}^\dagger c_{\pm k}$, the Lindblad jump operators associated with transitions
from $\ket{n_t^{(k)}}$ to $\ket{m_t^{(k)}}$ assume the
general form
\begin{align}
L_{mn}^{(k)}(t)
=\ket{m_t^{(k)}}\bra{n_t^{(k)}}
=\mathcal{A}^k_{m}(t)
(1-\hat{n}_k)(1-\hat{n}_{-k})
\mathcal{A}_{n}^{k\dagger}(t).
\label{eq:general_lindblad_fermionic}
\end{align}
Here, $m,n\in\{1,2,3,4\}$, with
$L_{nm}^{(k)}(t)=[L_{mn}^{(k)}(t)]^\dagger$.

\section{Thermalization stroke with STA}\label{App:Thermlaisation_STA}

\begin{figure*}[t]
    \centering
    \includegraphics[width=0.85\textwidth]
    {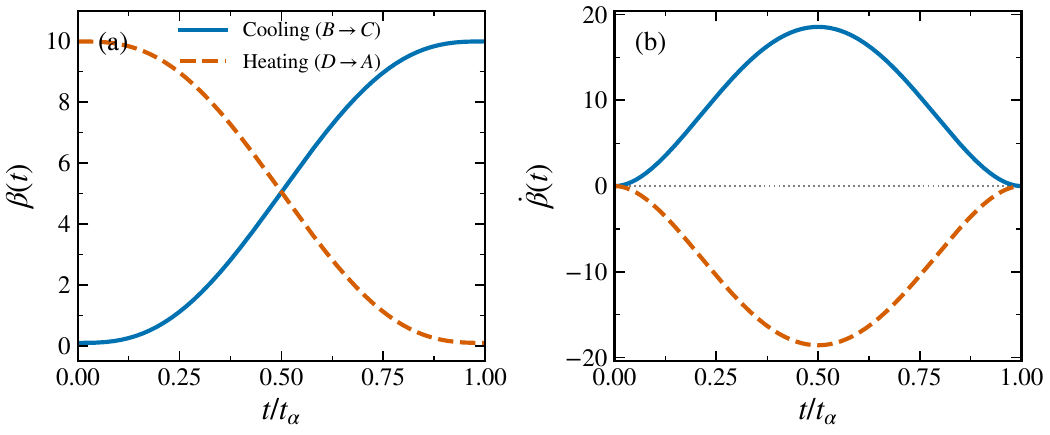}
    \caption{
    (a) Inverse temperature $\beta(t)$ and
    (b) its rate of change $\dot{\beta}(t)$
    as functions of the $t/t_\alpha$
    during the cooling (solid blue lines) and
    heating (dashed orange lines) strokes.
    The parameters are $\beta_h=0.1$,
    $\beta_c=10$, and $t_\alpha=1$.
    }
    \label{fig:beta_t}
\end{figure*}

To engineer finite-time thermalization strokes, we
vary the inverse temperature $\beta(t)$ appearing in
Eq.~\eqref{eq:CT_Gibbs_state}  from $\beta_h$ to
$\beta_c$ (or vice versa) according to the following
quintic protocol(see Fig.(\ref{fig:beta_t}):
\begin{equation}
\label{eq:beta_t}
\beta(t)
=
\beta_0+(\beta_f-\beta_0)
\left(10s^3-15s^4+6s^5\right),
\end{equation}
where $s=t/\tau_\alpha$ with $\tau_\alpha(\alpha = BC, DA)$ is the duration of the thermalization stroke. 
Here, $(\beta_0,\beta_f)=(\beta_h,\beta_c)$ and
$(\beta_c,\beta_h)$ correspond to the cooling($ B \to C$)
and heating strokes( $D \to A)$, respectively. 
The corresponding rate of change of the inverse
temperature is given by
\begin{equation}
\label{eq:beta_dot}
\dot{\beta}(t)
=
\frac{30(\beta_f-\beta_0)}{\tau_\alpha}
s^2(1-s)^2.
\end{equation}

This choice ensures a smooth variation of the
inverse temperature, with vanishing first and
second derivatives at the boundaries, i.e.,
\begin{equation}
\dot{\beta}(0)=\dot{\beta}(\tau_\alpha)
=
\ddot{\beta}(0)=\ddot{\beta}(\tau_\alpha)=0.
\end{equation}
Consequently, the engineered dissipative transition
rates associated with the variation of the Gibbs-state
populations vanish at the boundaries of the
thermalization strokes.

\section{Derivation of heat and work under STA}\label{App:STA_heat_work}
In this Appendix we derive the work and heat exchange under the STA protocol. Instantaneous heat and work rate given in Eq.~(\ref{eq:unified_STA_heat_work}) are valid for
simultaneous variations of the transverse field
$h(t)$ and the inverse temperature $\beta(t)$,
provided that the WM follows the instantaneous
Gibbs-state trajectory(see Eq. \eqref{eq:CT_Gibbs_state}) 
\subsection{Heat and work during the isothermal strokes}

During the isothermal strokes, the inverse temperature, $\beta$
remains constant, while the transverse field, and hence
$\epsilon_k$, varies with time.
Integrating Eq.~\eqref{eq:unified_STA_heat_work}
over the duration of an isothermal stroke, we obtain
\ba
W_{\rm STA}^{(k)}
&=&
-\int_{t_i}^{t_f}dt\,
\dot\epsilon_k
\tanh\left(\frac{\beta\epsilon_k}{2}\right)
\nonumber\\
&=&
-\int_{\epsilon_{k,i}}^{\epsilon_{k,f}}
d\epsilon_k\,
\tanh\left(\frac{\beta\epsilon_k}{2}\right) \non\\
&=&
-\frac{2}{\beta}
\ln
\frac{\cosh(\beta\epsilon_{k,f}/2)}
{\cosh(\beta\epsilon_{k,i}/2)}.
\label{eq:app_STA_isothermal_work}
\ea

For the hot isothermal stroke $A\to B$, we have
$\beta=\beta_h$,
$\epsilon_{k,i}=\epsilon_k(h_c)$, and
$\epsilon_{k,f}=\epsilon_k(h_h)$.
Similarly, for the cold isothermal stroke $C\to D$,
we have $\beta=\beta_c$,
$\epsilon_{k,i}=\epsilon_k(h_h)$, and
$\epsilon_{k,f}=\epsilon_k(h_c)$.
Summing over all momentum modes yields the work
expressions given in
Eq.~\eqref{eq:TFIM_STA_work_stroke}.

To evaluate the heat exchanged during an isothermal
stroke, we set $\dot\beta=0$ in
Eq.~\eqref{eq:unified_STA_heat_work}, yielding
\begin{equation}
\dot Q_{\rm STA}^{(k)}
=
-\frac{\beta\epsilon_k\dot\epsilon_k}{2}
\operatorname{sech}^2
\left(\frac{\beta\epsilon_k}{2}\right).
\end{equation}
Integration over the stroke duration gives
\begin{equation}
Q_{\rm STA}^{(k)}
=
-\frac{\beta}{2}
\int_{\epsilon_{k,i}}^{\epsilon_{k,f}}
d\epsilon_k\,
\epsilon_k
\operatorname{sech}^2
\left(\frac{\beta\epsilon_k}{2}\right).
\end{equation},
Furthermore, one can simplify using the integration by parts, and obtain 
\begin{equation}
Q_{\rm STA}^{(k)}
=
\frac{1}{\beta}
\left[
\Phi(\beta\epsilon_{k,f})
-
\Phi(\beta\epsilon_{k,i})
\right],
\label{eq:app_STA_isothermal_heat}
\end{equation}
where
\begin{equation}
\Phi(x)
=
2\ln\cosh\left(\frac{x}{2}\right)
-
x\tanh\left(\frac{x}{2}\right).
\end{equation}
Evaluating Eq.~\eqref{eq:app_STA_isothermal_heat}
for the hot and cold isothermal strokes and summing
over all momentum modes yields
Eq.~\eqref{eq:TFIM_STA_isothermal_heat}.
\subsection{Heat exchange during the thermalization strokes}

During the thermalization strokes $B\to C$ and
$D\to A$, the transverse field remains constant,
while the inverse temperature varies according to
the protocol described in
Appendix~\ref{App:Thermlaisation_STA}.
Consequently, $\dot\epsilon_k=0$, and
$W_{\rm STA}^{(k)}=0.$ On the other hand, the heat rate becomes
\begin{align}
\dot Q_{\rm STA}^{(k)}
=
-\frac{\epsilon_k^2}{2}\dot\beta
\operatorname{sech}^2
\left(\frac{\beta\epsilon_k}{2}\right)
=
-\epsilon_k\frac{d}{dt}
\tanh\left(\frac{\beta\epsilon_k}{2}\right).
\end{align}
Integrating over the thermalization duration,
we obtain
\ba
Q_{\rm STA}^{(k)}
&=&
-\frac{\epsilon_k^2}{2}
\int_{\beta_0}^{\beta_f}d\beta\,
\operatorname{sech}^2
\left(\frac{\beta\epsilon_k}{2}\right)
\nonumber\\
&=&
-\epsilon_k
\left[
\tanh\left(\frac{\beta_f\epsilon_k}{2}\right)
-
\tanh\left(\frac{\beta_0\epsilon_k}{2}\right)
\right].
\label{eq:app_STA_thermalization_heat}
\ea

For the cooling stroke $B\to C$, we have
$\epsilon_k=\epsilon_k(h_h)$ and
$(\beta_0,\beta_f)=(\beta_h,\beta_c)$.
For the heating stroke $D\to A$, we have
$\epsilon_k=\epsilon_k(h_c)$ and
$(\beta_0,\beta_f)=(\beta_c,\beta_h)$.
Substituting these values into
Eq.~\eqref{eq:app_STA_thermalization_heat}
and summing over all momentum modes yields
Eq.~\eqref{eq:TFIM_STA_thermalization_heat}.

%\bibliography{Reference.bib}
%% .bbl file starts here 
\end{document}